\IfFileExists{revtex4-2.cls}
 {\documentclass[aps,prl,reprint,superscriptaddress,floatfix]{revtex4-2}}
 {\documentclass[aps,prl,reprint,superscriptaddress,floatfix]{revtex4-1}}
\usepackage[utf8]{inputenc}

\usepackage{amsmath,amssymb,amsfonts,bm}
\usepackage{graphicx}
\usepackage{booktabs}
\usepackage{xcolor}
\usepackage[colorlinks=true,
            linkcolor=blue,
            citecolor=blue,
            urlcolor=blue]{hyperref}

\begin{document}

\title{Triplet Pairing in an Altermagnetic Hubbard Model for Ultracold Atoms}
\author{Tao Cheng}
\affiliation{Department of Physics and Guangdong Basic Research Center of Excellence for Quantum Science, Southern University of Science and Technology, Shenzhen 518055, China}
\affiliation{Shenzhen Key Laboratory of Advanced Quantum Functional Materials and Devices, Southern University of Science and Technology, Shenzhen 518055, China}
\author{Wei-Jian Liang}
\affiliation{Department of Physics and Guangdong Basic Research Center of Excellence for Quantum Science, Southern University of Science and Technology, Shenzhen 518055, China}
\affiliation{Shenzhen Key Laboratory of Advanced Quantum Functional Materials and Devices, Southern University of Science and Technology, Shenzhen 518055, China}
\author{Jian-Jian Miao}
\email{miaojianjian@quantumsc.cn}
\affiliation{Quantum Science Center of Guangdong-Hong Kong-Macao Greater Bay Area (Guangdong), Shenzhen 518045, China}
\affiliation{Department of Physics and Guangdong Basic Research Center of Excellence for Quantum Science, Southern University of Science and Technology, Shenzhen 518055, China}
\author{Wei-Qiang Chen}
\email{chenwq@sustech.edu.cn}
\affiliation{Department of Physics and Guangdong Basic Research Center of Excellence for Quantum Science, Southern University of Science and Technology, Shenzhen 518055, China}
\affiliation{Shenzhen Key Laboratory of Advanced Quantum Functional Materials and Devices, Southern University of Science and Technology, Shenzhen 518055, China}
\affiliation{Quantum Science Center of Guangdong-Hong Kong-Macao Greater Bay Area (Guangdong), Shenzhen 518045, China}
\date{\today}

\begin{abstract}

We study pairing in an altermagnetic Hubbard model proposed for ultracold atoms within the random-phase approximation. We find that diagonal-bond spin-triplet \(p\)-wave pairing dominates over singlet pairing in a finite parameter regime. This competition is governed by Fermi-surface evolution: as the \(\alpha\) pockets shrink toward the Lifshitz transition, the dominant wave vector of the magnetic response shifts toward \(\Gamma\) in the folded Brillouin zone, increasing the relative importance of small-momentum altermagnetic fluctuations. Near the magnetic instability, these fluctuations favor triplet pairing. The leading triplet channel belongs to the two-dimensional \(E_u\) representation, which supports two topologically distinct candidate configurations: a chiral state with \(|C_{\mathrm{tot}}|=6\) and a helical state with a nontrivial \(\mathbb{Z}_2\) invariant in class DIII, \(\nu_{\mathrm{DIII}}=1\). Our results establish Fermi-surface evolution as a means to control pairing and point to topological triplet superfluidity in ultracold atoms.

\end{abstract}

\maketitle

Unconventional superconductivity is often intertwined with magnetic fluctuations, which mediate effective interactions between Cooper pairs and can favor distinct pairing symmetries~\cite{UC1}. While ferromagnetic fluctuations tend to promote spin-triplet pairing, antiferromagnetic fluctuations are commonly associated with spin-singlet pairing~\cite{UC1,UC2,UC3,UC4}. The emergence of altermagnetism has opened new opportunities for exploring unconventional superconductivity beyond these conventional magnetic settings. Altermagnets exhibit vanishing net magnetization together with momentum-dependent spin splitting arising from their magnetic crystal symmetries rather than spin-orbit coupling~\cite{Alter1,Alter2,Alter3,Alter4}. A variety of unconventional superconducting states, including parity-mixed, odd-parity, and finite-momentum pairing, have been proposed in altermagnets~\cite{paritymixed,AlterSC1,paritymixed2,paritymixed3,pwave,pwave1,pwave2,pwave3,pwave4,AMandSC1,AMandSC2,AMandSC3,AMandSC4,AMandSC5,AMandSC6,AMandSC7,AMandSC8,AMandSC9,AMandSC10,pwave10,fluctuations1,exotic,FFLO1,FFLO2,FFLO3,FFLO4,PDW1,AlterSC2,SLP,AMandSC11}. Wu et al. showed that the spatial range and sublattice structure of altermagnetic fluctuations can favor distinct pairing states, including conventional spin-triplet \(p\)-wave and intra-unit-cell spin-singlet pairing~\cite{AMfluctuationPRL}. However, how doping-driven changes in individual Fermi pockets reshape altermagnetic fluctuations and consequently govern the competition between spin-singlet and spin-triplet pairing remains an open question.

Ultracold fermionic atoms in optical lattices provide a promising platform for addressing this question. Their high degree of tunability allows the lattice parameters and filling to be systematically varied, offering control over the band structure and Fermi-surface topology and thereby enabling investigations of their effects on magnetic fluctuations and pairing competition. In particular, the altermagnetic Hubbard (AMH) model with anisotropic next-nearest-neighbor hopping has been proposed as a means of realizing \(d\)-wave altermagnetism with ultracold fermionic atoms in optical lattices~\cite{coldatom}.

\begin{figure}[t]
    \centering
    \includegraphics[width=1\linewidth]{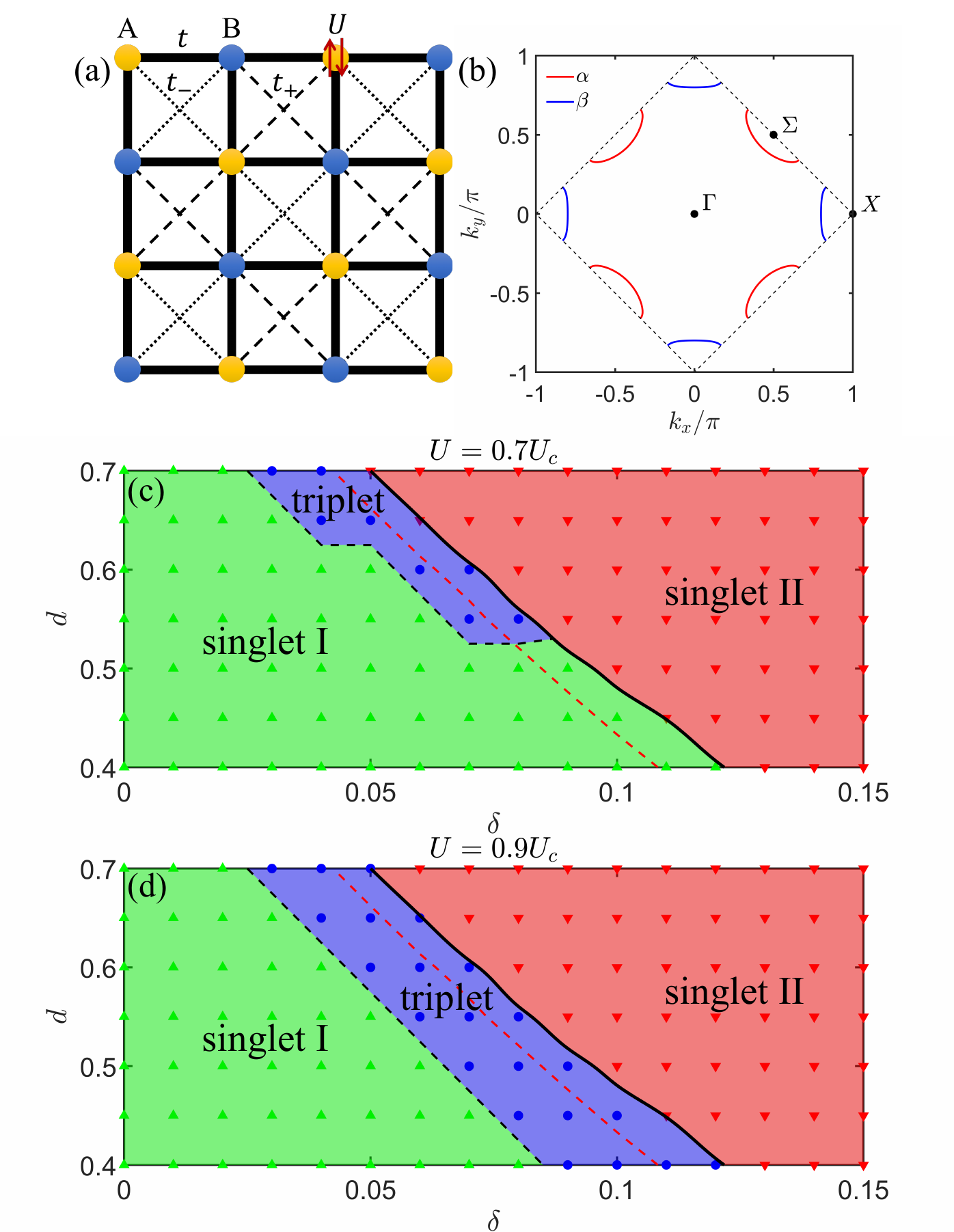}
    \caption{Pairing phase diagram and electronic structure of the AMH model. (a) Schematic of the model, showing the nearest-neighbor hopping \(t\), anisotropic next-nearest-neighbor hoppings \(t_\pm=t'(1\pm d)\), and on-site interaction \(U\). (b) Fermi surface of the NM$_1$ normal state, with the \(\alpha\) and \(\beta\) bands shown in red and blue, respectively. (c),(d) Pairing phase diagrams in the \(\delta\)-\(d\) plane for \(U/U_c=0.7\) and \(0.9\), respectively. The green, blue, and red regions denote the leading singlet I, triplet, and singlet II pairing instabilities, respectively. The black solid line marks the Lifshitz transition between the NM$_1$ and NM$_0$ regimes, at which the \(\alpha\) pockets disappear. The red dashed line indicates \(n_e^{(\alpha)}=0.01\), and the black dashed line marks the crossover at which the leading singlet and triplet pairing eigenvalues become nearly equal.}
    \label{fig:phasediagram}
\end{figure}

In this paper, we study the AMH model, which features two normal-state bands, \(\alpha\) and \(\beta\), with the \(\alpha\) band forming closed Fermi-surface pockets centered around the symmetry-related \(\Sigma = (\pi/2, \pi/2)\) points in the folded Brillouin zone. We find that, over a broad range of $t'$ and $d$, diagonal-bond $p$-wave pairing becomes the leading instability when the $\alpha$ pockets are sufficiently small but remain finite. As hole doping increases, the $\alpha$ pockets shrink toward the Lifshitz transition, and the resulting Fermi-surface evolution controls the competition between spin-triplet and spin-singlet pairing. In particular, the dominant magnetic response shifts toward $\Gamma$ in the folded Brillouin zone, enhancing the relative importance of small-momentum altermagnetic fluctuations and favoring triplet pairing near the magnetic instability. The leading triplet channel belongs to the two-dimensional \(E_u\) representation, whose two degenerate components give rise to distinct chiral and helical pairing states with different topological properties. Our results establish Fermi-pocket evolution as a tunable means of controlling altermagnetic-fluctuation-mediated pairing and point to a route toward topological triplet superfluidity with ultracold atoms.

The two-dimensional square-lattice AMH model reads~\cite{coldatom},
\begin{align}
H_{\rm AMH}&=-\sum_{i,j,\sigma} t_{ij}
c^\dagger_{i\sigma}c_{j\sigma}
+ U\sum_i n_{i\uparrow}n_{i\downarrow},
\end{align}
% with
% \begin{align}
% H_0
% &=
% -t\sum_{\langle i,j\rangle,\sigma}
% \left(
% c^\dagger_{i\sigma}c_{j\sigma}+{\rm H.c.}
% \right)
% -\mu\sum_{i,\sigma}n_{i\sigma}
% \nonumber\\
% &\quad
% -\sum_{\langle\langle i,j\rangle\rangle,\sigma}
% t_{ij}
% \left(
% c^\dagger_{i\sigma}c_{j\sigma}+{\rm H.c.}
% \right),\\
% H_{\rm int}
% &=
% U\sum_i n_{i\uparrow}n_{i\downarrow}.
% \end{align}
where $c_{i\sigma}$ annihilates a fermion with spin $\sigma$ at site $i$. 
$t_{ij} = t$ for nearest-neighbor hopping, while $t_{ij}$ for next-nearest-neighbor hopping is anisotropic and sublattice dependent.
On sublattice A, the hopping amplitudes along the $(1,1)/(-1,-1)$ and $(1,-1)/(-1,1)$ diagonal bonds are $t_{+}=t'(1+d)$ and $t_{-}=t'(1-d)$, respectively, 
with the two assignments interchanged on sublattice B [Fig.~\ref{fig:phasediagram}(a)]. $t'$ sets the overall next-nearest-neighbor hopping scale, 
while $d$ characterizes its anisotropy. The resulting two-sublattice structure gives rise to two normal-state bands, $\alpha$ and $\beta$, with Fermi surfaces that depend on $t'$, $d$, 
and the filling [Fig.~\ref{fig:phasediagram}(b)]. The $\alpha$ band forms small Fermi pockets centered at the $\Sigma$ points of the folded Brillouin zone, 
whose pocket size is characterized by its electron filling $n_e^{(\alpha)}$ (see Sec. I of the Supplemental Material~\cite{SM}). 
The overall electron filling is denoted by $1-\delta$, where $\delta$ is the hole doping measured from half filling. 
In the following, unless otherwise specified, we set \(t=1\), \(t'=0.5\), \(d=0.5\), and \(T=0.01\). All momentum-space quantities are presented in the folded Brillouin zone. Unless otherwise specified, momentum-space calculations are performed on an \(N_k=128\times128\) grid, supplemented by adaptive refinement in the small-\(\alpha\)-pocket regime to ensure numerical accuracy. 

Previous studies of the AMH model have established that Néel-type altermagnetic order is favored at small $t'$, whereas stripe magnetic order is favored at large $t'$~\cite{ttd}. Accordingly, we refer to the paramagnetic metallic regime with finite $\alpha$ pockets in the small-$t'$ sector as NM$_1$, which is susceptible to Néel-type altermagnetic ordering. With increasing hole doping, the $\alpha$ pockets shrink and eventually disappear through a Lifshitz transition. We denote the resulting paramagnetic metallic regime without $\alpha$ pockets as NM$_0$, in contrast to NM$_1$.

\begin{figure}[t]
    \centering
    \includegraphics[width=1\linewidth]{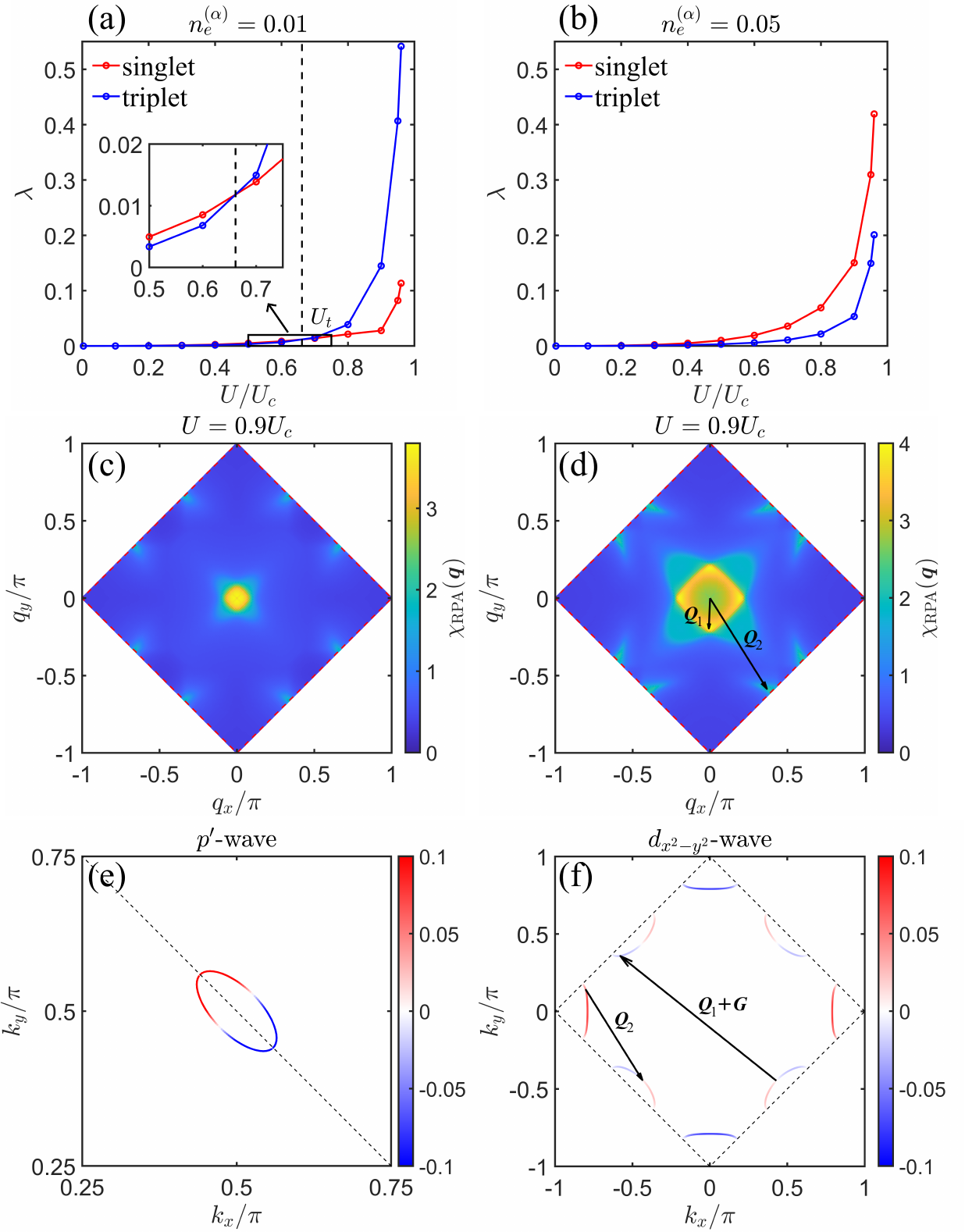}
    \caption{RPA results for two representative cases: (i) triplet-dominated, with \(d=0.5\), \(\delta=0.085\), and \(n_e^{(\alpha)}=0.01\); and (ii) singlet-dominated, with \(d=0.5\), \(\delta=0.031\), and \(n_e^{(\alpha)}=0.05\). (a), (b) Leading singlet and triplet pairing eigenvalues as functions of \(U/U_c\). (c), (d) Momentum-space distributions of the largest eigenvalue of the RPA spin-susceptibility matrix. \(\bm Q_1\) and \(\bm Q_2\) denote the central and zone-boundary peaks, respectively, in the folded Brillouin zone. (e), (f) Corresponding leading pairing eigenfunctions on the Fermi surfaces, with color indicating the sign and magnitude of the real gap function. The triplet eigenfunction in (e) represents one of the two degenerate \(E_u\) components. The relevant regions are enlarged for clarity, and the Fermi-surface contours are extended beyond the folded Brillouin-zone boundary for visualization. In (f), the indicated scattering connections involve \(\bm Q_2\) and \(\bm Q_1+\bm G\), where \(\bm G\) is a reciprocal-lattice vector.}
    \label{fig:pwave}
\end{figure}

We next investigate the superconducting instabilities
of the AMH model within RPA~\cite{RPA1,RPA2,RPA3,RPAsingleband}. Starting from the noninteracting susceptibility $\chi^{(0)}$, the spin and charge susceptibilities are renormalized as
\begin{align}
\chi^{(s)}(\bm q,i\omega_n)
&=
\left[1-\chi^{(0)}(\bm q,i\omega_n)U\right]^{-1}
\chi^{(0)}(\bm q,i\omega_n),\\
\chi^{(c)}(\bm q,i\omega_n)
&=
\left[1+\chi^{(0)}(\bm q,i\omega_n)U\right]^{-1}
\chi^{(0)}(\bm q,i\omega_n),
\end{align}
where the susceptibilities and interaction are matrices in the sublattice basis. We characterize the magnetic response using the largest eigenvalue of the zero-frequency RPA spin-susceptibility matrix, which we denote by $\chi_{\mathrm{RPA}}(\bm{q})$. The magnetic instability occurs when
$\max_{\bm q}\lambda_{\max}[U\chi^{(0)}(\bm q,0)]=1$,
where $\lambda_{\max}$ denotes the largest eigenvalue. We denote
the corresponding critical interaction by $U_c$ and the wave
vector at which the maximum is attained by $\bm Q$.

On the paramagnetic side, \(U<U_c\), the exchange of short-range spin and charge fluctuations between Cooper pairs generates an effective pairing interaction vertex $V^{ab}(\bm{k},\bm{q})$, leading to the following linearized gap equation near the pairing temperature $T_{c}$ (see Sec. III of the Supplemental Material~\cite{SM}):
\begin{equation}\label{eq:linear}
\lambda\Delta_a(\bm k)=-\frac{1}{(2\pi)^2}
\sum_b
\oint_{\rm FS} dq_{\parallel}
\frac{V^{ab}(\bm k,\bm q)}
{v_F^b(\bm q)}
\Delta_b(\bm q).
\end{equation}
Here, $b$ labels the Fermi-surface band, $v_F^b(\bm q)$ is the Fermi velocity, and $q_\parallel$ denotes the tangential coordinate along the Fermi surface. After discretization, Eq.~\eqref{eq:linear} becomes an eigenvalue problem, with the eigenvector $\Delta_a(\bm{k})$ describing the gap form factor and the eigenvalue $\lambda$ determining the pairing scale through $T_{c}\propto e^{-1/\lambda}$. 

The resulting pairing phase diagram for intermediate values of \(d\), computed on an \(N_k=96\times 96\) grid, is shown in Figs.~\ref{fig:phasediagram}(c) and \ref{fig:phasediagram}(d). The black solid line marks the Lifshitz transition separating the NM\(_1\) regime, with an \(\alpha\) pocket, from the NM\(_0\) regime, where this pocket is absent. Within NM\(_1\), triplet pairing becomes dominant in the small-\(\alpha\)-pocket regime (blue), which lies near the \(n_e^{(\alpha)}=0.01\) contour (red dashed line). As the system approaches half-filling, singlet pairing takes over across the dashed boundary, where the leading singlet and triplet eigenvalues become nearly equal. Within the parameter range considered, singlet pairing is dominant throughout NM\(_0\) (red), with no triplet-leading regime. This indicates that a finite \(\alpha\) pocket is necessary for triplet pairing to dominate. This triplet-leading regime persists over a broad parameter range, \(0.1\leq t'\leq 0.5\) and \(0.1\leq d\leq 0.9\), and expands as \(U\) approaches the magnetic-instability threshold \(U_c\) (see Sec. IV of the Supplemental Material~\cite{SM}).

To quantify the pairing competition, we consider two representative \(\alpha\)-pocket sizes at \(d=0.5\): a small pocket with \(n_e^{(\alpha)}=0.01\) (\(\delta=0.085\)) and a large pocket with \(n_e^{(\alpha)}=0.05\) (\(\delta=0.031\)). The corresponding magnetic responses and leading gap functions are shown in Figs.~\ref{fig:pwave}(c)--\ref{fig:pwave}(f). The momentum-space distributions of the largest eigenvalue of the RPA spin-susceptibility matrix exhibit markedly different structures for the two fillings: the response is concentrated near \(\Gamma\) for small \(\alpha\) pockets, whereas two prominent peaks, \(\bm Q_1\) and \(\bm Q_2\), emerge near the center and boundary of the folded Brillouin zone, respectively, for large pockets. These distinct responses are accompanied by different leading pairing symmetries. The leading gap functions exhibit \(p'\)-wave and \(d_{x^2-y^2}\)-wave symmetries in the small- and large-pocket cases, respectively [Figs.~\ref{fig:pwave}(e) and \ref{fig:pwave}(f)]. The triplet eigenvalue is twofold degenerate, with the corresponding eigenfunctions transforming according to the two-dimensional irreducible representation \(E_u\) of \(D_{4h}\)~\cite{sym1,sym2}. Its two components are dominated by the diagonal-bond harmonics \(\sin(k_x+k_y)\) and \(\sin(k_y-k_x)\), which we refer to as \(p'\)-wave basis functions. This diagonal-bond structure reflects the sublattice-dependent next-nearest-neighbor hopping and distinguishes the \(E_u\) state from a conventional nearest-neighbor \(p\)-wave state. As shown in Figs.~\ref{fig:pwave}(a) and \ref{fig:pwave}(b), in the small-pocket case, the leading triplet and singlet eigenvalues cross at \(U_t\approx 0.66U_c\), above which triplet pairing becomes dominant. Here, \(U_t\) denotes the singlet--triplet crossover interaction, defined by \(\lambda_1^{(t)}=\lambda_1^{(s)}\). By contrast, in the large-pocket case, the triplet eigenvalue remains subleading throughout the paramagnetic regime, despite increasing dramatically with \(U\).

\begin{figure}[t]
    \centering
    \includegraphics[width=1\linewidth]{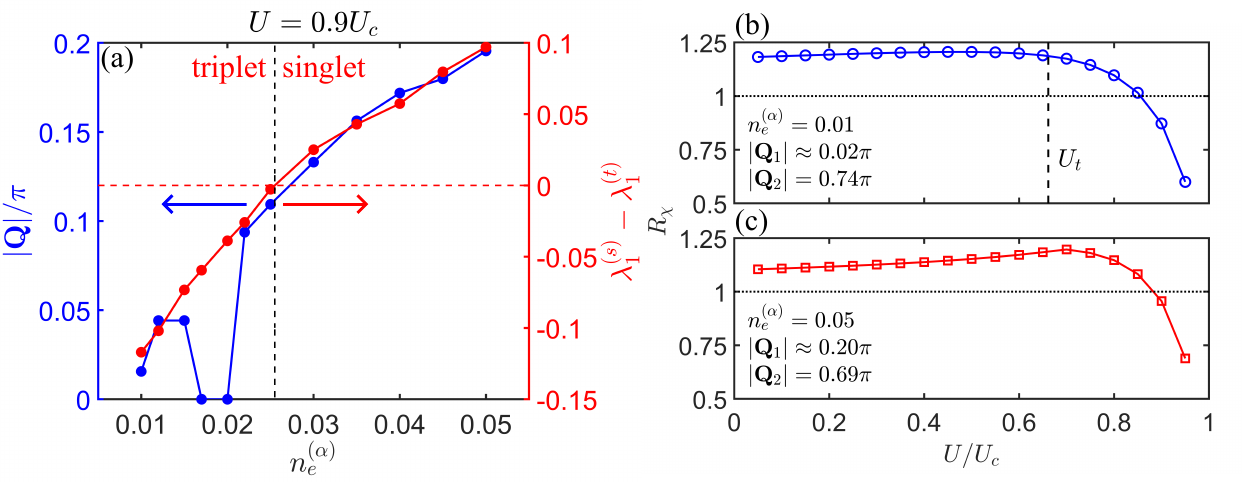}
    \caption{Evolution of the magnetic response and pairing competition with \(\alpha\)-pocket filling. (a) Magnitude of the wave vector \(|\bm Q|\) at which the RPA spin susceptibility is maximal, and the difference between the leading singlet and triplet eigenvalues, \(\lambda_1^{(s)}-\lambda_1^{(t)}\), as functions of \(n_e^{(\alpha)}\), with \(U=0.9U_c\). The two quantities are read from the left and right axes, respectively; the red dashed line marks \(\lambda_1^{(s)}=\lambda_1^{(t)}\). (b),(c) Ratio of the AA–AA spin-susceptibility peak heights, \(R_\chi\equiv\chi_{11}^{(s)11}(\bm{Q}_2)/\chi_{11}^{(s)11}(\bm{Q}_1)\), as a function of \(U/U_c\) for \(n_e^{(\alpha)}=0.01\) and \(0.05\), respectively. Here, \(\bm{Q}_1\) and \(\bm{Q}_2\) denote the central and zone-boundary peaks of \(\chi_{11}^{(s)11}\).}
    \label{fig:pocket}
\end{figure}

To clarify the magnetic origin of the pairing competition, we examine how the magnetic response evolves with the \(\alpha\)-pocket size. As the \(\alpha\) pockets shrink, the dominant magnetic wave vector moves toward \(\Gamma\), while \(\lambda_1^{(s)}-\lambda_1^{(t)}\) decreases and eventually becomes negative at sufficiently large \(U\) [Fig.~\ref{fig:pocket}(a)]. The peak-height ratio \(R_\chi\) further shows that the central peak becomes dominant at a lower interaction strength for smaller pockets and is located closer to \(\Gamma\) (\(|\bm Q_1|\approx 0.02\pi\) versus \(0.2\pi\)) [Figs.~\ref{fig:pocket}(b) and \ref{fig:pocket}(c)]. These results reveal a close connection between the \(\alpha\)-pocket size, the momentum structure of the magnetic response, and the competition between singlet and triplet pairing. This behavior can be understood in light of the distinct pairing tendencies of long- and short-wavelength altermagnetic fluctuations identified in Ref.~\cite{AMfluctuationPRL}: long-wavelength fluctuations favor conventional spin-triplet \(p\)-wave pairing, whereas short-wavelength fluctuations can promote intra-unit-cell pairing, whose symmetry depends on the Fermi-surface geometry. In our model, the response concentrated near \(\Gamma\) for small \(\alpha\) pockets is consistent with the enhanced triplet pairing tendency. For larger pockets, the coexistence of central and zone-boundary peaks gives rise to scattering processes that connect Fermi-surface regions with opposite signs of the \(d_{x^2-y^2}\)-wave gap, favoring singlet pairing [Fig.~\ref{fig:pwave}(f)].

\begin{figure}[t]
    \centering
    \includegraphics[width=1\linewidth]{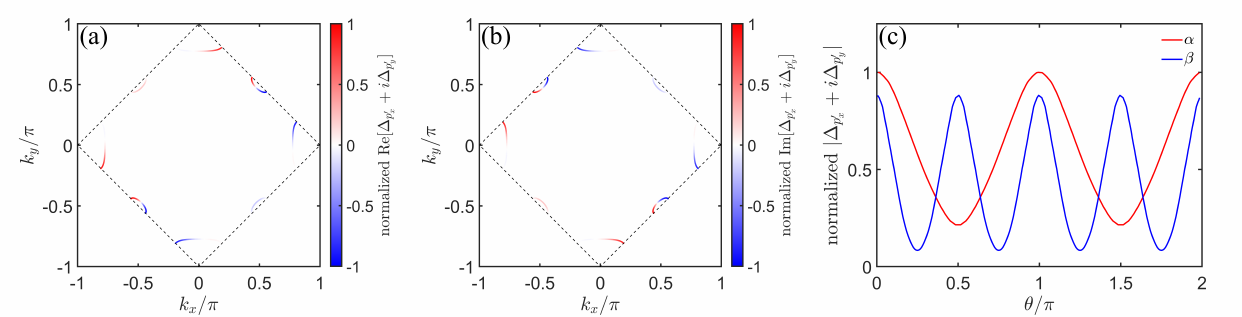}
    \caption{Self-consistent solution of the nonlinear gap equation at the representative triplet-dominated point with $d = 0.5$, $n_e^{(\alpha)}= 0.01$, and $U=0.9U_c$. (a), (b) Fermi-surface distributions of the real and imaginary parts, respectively, of the self-consistent chiral \(p'\)-wave gap, \((\Delta_{p'_x}+i\Delta_{p'_y})/\Delta_{\max}\), where \(\Delta_{\max}\) is the maximum gap magnitude on the Fermi surface. (c) Angular dependence of the normalized gap magnitude along the \(\beta\) pocket centered at \(X\) (blue line) and the \(\alpha\) pocket centered at \(\Sigma\) (red line).}
    \label{fig:TSC}
\end{figure}

The linearized gap equation identifies two degenerate \(E_u\) components but does not determine their relative phase. We therefore solve the nonlinear gap equation within a scalar spin-triplet ansatz (see Sec. V of the Supplemental Material~\cite{SM}), expanding the gap in terms of the two degenerate leading eigenfunctions. The self-consistent solution favors a relative phase of \(\pi/2\), yielding a nodeless chiral \(p'_x+ip'_y\) state on the Fermi surface [Figs.~\ref{fig:TSC}(a)–\ref{fig:TSC}(c)], consistent with the energetic preference for time-reversal-symmetry breaking within this ansatz~\cite{MengCheng}. The corresponding \(\bm d\)-vector is
\begin{equation}
\bm d_{\rm ch}=\hat{\bm z}(p'_x+ip'_y).
\end{equation}
Beyond the scalar spin-triplet ansatz, a distinct helical configuration is also allowed in the full spin-triplet pairing space~\cite{chiralandhelicaldeg}
\begin{equation}
\bm d_{\rm hel}=\hat{\bm x}p'_x+\hat{\bm y}p'_y.
\end{equation}
These two configurations have identical gap magnitudes:
\begin{equation}
|\bm d_{\rm ch}|^2=|\bm d_{\rm hel}|^2=|p'_x|^2+|p'_y|^2.
\end{equation}
Moreover, both satisfy \(\bm d\times\bm d^*=0\), hence the spin-dependent contribution $\pm|i\bm d\times\bm d^*|$ vanishes in both cases, yielding identical quasiparticle spectra  $E_\nu^2=\epsilon_\nu^2+|p'_x|^2+|p'_y|^2$. Here, $\epsilon_\nu$ denotes the normal-state dispersion of the \(\nu\)-th band. Thus, the chiral and helical configurations are degenerate in mean-field energy.

Despite being degenerate in energy, the two states exhibit distinct topological properties. We calculate the Chern number within the weak-pairing formulation (see Sec. VI of the Supplemental Material~\cite{SM}). In the absence of spin-orbit coupling (SOC), spin-rotation symmetry ensures that continuous rotations of the \(\bm d\)-vector do not change the Chern number, provided the quasiparticle gap remains open. The chiral solution has a total Chern number of \(|C_{\mathrm{tot}}|=6\), and hence supports chiral edge modes. In contrast, the helical state preserves time-reversal symmetry and its two spin sectors carry opposite Chern numbers, \(C_{\uparrow}=3\) and \(C_{\downarrow}=-3\). Therefore, the corresponding DIII \(\mathbb{Z}_2\) invariant is nontrivial, and hence it belongs to symmetry class DIII and has helical Majorana edge modes~\cite{chernnumber2}. Though the two states are degenerate in our calculations, SOC may lift the degeneracy and select the energetically favored state, an issue left for future investigation.

From an experimental perspective, our results suggest a route to altermagnetism-driven topological superfluidity with ultracold atoms. The optical-lattice proposal of Das et al.~\cite{coldatom} provides a tunable implementation of the underlying AMH model, in which the alternating diagonal hoppings \(t_{\pm}=t'(1\pm d)\) can be controlled through the lattice-potential parameters. The onsite interaction \(U\) can also be tuned via Feshbach resonances. By tuning the lattice parameters, the interaction strength, and the filling, one can access the small-\(\alpha\)-pocket regime, where sufficiently strong altermagnetic fluctuations favor triplet pairing. Both chiral and helical configurations belonging to the same \(E_u\) representation are candidate states, each exhibiting distinct topological characteristics. Their edge states may be probed using spatially resolved radio-frequency spectroscopy.

\paragraph*{Acknowledgments---}We thank Jize Zhao for helpful discussions. This work was supported by the National Key Research and Development Program of China (Grant No. 2024YFA1408101), the National Natural Science Foundation of China (Grant Nos. 12334002 and 12404171), the Guangdong Provincial Quantum Science Strategic Initiative Grant No. SZZX2401001, the Science, Technology and Innovation Commission of Shenzhen Municipality (No. ZDSYS20190902092905285), the Guangdong Project (Grant No. 2024QN11X176), and the Center for Computational Science and Engineering at Southern University of Science and Technology.

\paragraph*{Data availability---}The data that support the findings of this article are available from the corresponding authors upon reasonable request.

\IfFileExists{apsrev4-2.bst}{\bibliographystyle{apsrev4-2}}{\bibliographystyle{apsrev4-1}}
\bibliography{ref}

\begin{thebibliography}{51}%
\makeatletter
\providecommand \@ifxundefined [1]{%
 \@ifx{#1\undefined}
}%
\providecommand \@ifnum [1]{%
 \ifnum #1\expandafter \@firstoftwo
 \else \expandafter \@secondoftwo
 \fi
}%
\providecommand \@ifx [1]{%
 \ifx #1\expandafter \@firstoftwo
 \else \expandafter \@secondoftwo
 \fi
}%
\providecommand \natexlab [1]{#1}%
\providecommand \enquote  [1]{``#1''}%
\providecommand \bibnamefont  [1]{#1}%
\providecommand \bibfnamefont [1]{#1}%
\providecommand \citenamefont [1]{#1}%
\providecommand \href@noop [0]{\@secondoftwo}%
\providecommand \href [0]{\begingroup \@sanitize@url \@href}%
\providecommand \@href[1]{\@@startlink{#1}\@@href}%
\providecommand \@@href[1]{\endgroup#1\@@endlink}%
\providecommand \@sanitize@url [0]{\catcode `\\12\catcode `\$12\catcode `\&12\catcode `\#12\catcode `\^12\catcode `\_12\catcode `\%12\relax}%
\providecommand \@@startlink[1]{}%
\providecommand \@@endlink[0]{}%
\providecommand \url  [0]{\begingroup\@sanitize@url \@url }%
\providecommand \@url [1]{\endgroup\@href {#1}{\urlprefix }}%
\providecommand \urlprefix  [0]{URL }%
\providecommand \Eprint [0]{\href }%
\providecommand \doibase [0]{http://dx.doi.org/}%
\providecommand \selectlanguage [0]{\@gobble}%
\providecommand \bibinfo  [0]{\@secondoftwo}%
\providecommand \bibfield  [0]{\@secondoftwo}%
\providecommand \translation [1]{[#1]}%
\providecommand \BibitemOpen [0]{}%
\providecommand \bibitemStop [0]{}%
\providecommand \bibitemNoStop [0]{.\EOS\space}%
\providecommand \EOS [0]{\spacefactor3000\relax}%
\providecommand \BibitemShut  [1]{\csname bibitem#1\endcsname}%
\let\auto@bib@innerbib\@empty
%</preamble>
\bibitem [{\citenamefont {Scalapino}(2012)}]{UC1}%
  \BibitemOpen
  \bibfield  {author} {\bibinfo {author} {\bibfnamefont {D.~J.}\ \bibnamefont {Scalapino}},\ }\href {\doibase 10.1103/RevModPhys.84.1383} {\bibfield  {journal} {\bibinfo  {journal} {Rev. Mod. Phys.}\ }\textbf {\bibinfo {volume} {84}},\ \bibinfo {pages} {1383} (\bibinfo {year} {2012})}\BibitemShut {NoStop}%
\bibitem [{\citenamefont {Moriya}\ and\ \citenamefont {Ueda}(2003)}]{UC2}%
  \BibitemOpen
  \bibfield  {author} {\bibinfo {author} {\bibfnamefont {T.}~\bibnamefont {Moriya}}\ and\ \bibinfo {author} {\bibfnamefont {K.}~\bibnamefont {Ueda}},\ }\href {\doibase 10.1088/0034-4885/66/8/202} {\bibfield  {journal} {\bibinfo  {journal} {Rep. Prog. Phys.}\ }\textbf {\bibinfo {volume} {66}},\ \bibinfo {pages} {1299} (\bibinfo {year} {2003})}\BibitemShut {NoStop}%
\bibitem [{\citenamefont {Chubukov}\ \emph {et~al.}(2008)\citenamefont {Chubukov}, \citenamefont {Pines},\ and\ \citenamefont {Schmalian}}]{UC3}%
  \BibitemOpen
  \bibfield  {author} {\bibinfo {author} {\bibfnamefont {A.~V.}\ \bibnamefont {Chubukov}}, \bibinfo {author} {\bibfnamefont {D.}~\bibnamefont {Pines}}, \ and\ \bibinfo {author} {\bibfnamefont {J.}~\bibnamefont {Schmalian}},\ }in\ \href {\doibase 10.1007/978-3-540-73253-2_22} {\emph {\bibinfo {booktitle} {Superconductivity: Conventional and Unconventional Superconductors}}},\ \bibinfo {editor} {edited by\ \bibinfo {editor} {\bibfnamefont {K.~H.}\ \bibnamefont {Bennemann}}\ and\ \bibinfo {editor} {\bibfnamefont {J.~B.}\ \bibnamefont {Ketterson}}}\ (\bibinfo  {publisher} {Springer},\ \bibinfo {address} {Berlin, Heidelberg},\ \bibinfo {year} {2008})\ pp.\ \bibinfo {pages} {1349--1413}\BibitemShut {NoStop}%
\bibitem [{\citenamefont {Plakida}(2016)}]{UC4}%
  \BibitemOpen
  \bibfield  {author} {\bibinfo {author} {\bibfnamefont {N.~M.}\ \bibnamefont {Plakida}},\ }\href {\doibase 10.1016/j.physc.2016.10.002} {\bibfield  {journal} {\bibinfo  {journal} {Physica C: Superconductivity and its Applications}\ }\textbf {\bibinfo {volume} {531}},\ \bibinfo {pages} {39–59} (\bibinfo {year} {2016})}\BibitemShut {NoStop}%
\bibitem [{\citenamefont {\ifmmode~\check{S}\else \v{S}\fi{}mejkal}\ \emph {et~al.}(2022{\natexlab{a}})\citenamefont {\ifmmode~\check{S}\else \v{S}\fi{}mejkal}, \citenamefont {Sinova},\ and\ \citenamefont {Jungwirth}}]{Alter1}%
  \BibitemOpen
  \bibfield  {author} {\bibinfo {author} {\bibfnamefont {L.}~\bibnamefont {\ifmmode~\check{S}\else \v{S}\fi{}mejkal}}, \bibinfo {author} {\bibfnamefont {J.}~\bibnamefont {Sinova}}, \ and\ \bibinfo {author} {\bibfnamefont {T.}~\bibnamefont {Jungwirth}},\ }\href {\doibase 10.1103/PhysRevX.12.031042} {\bibfield  {journal} {\bibinfo  {journal} {Phys. Rev. X}\ }\textbf {\bibinfo {volume} {12}},\ \bibinfo {pages} {031042} (\bibinfo {year} {2022}{\natexlab{a}})}\BibitemShut {NoStop}%
\bibitem [{\citenamefont {\ifmmode~\check{S}\else \v{S}\fi{}mejkal}\ \emph {et~al.}(2022{\natexlab{b}})\citenamefont {\ifmmode~\check{S}\else \v{S}\fi{}mejkal}, \citenamefont {Sinova},\ and\ \citenamefont {Jungwirth}}]{Alter2}%
  \BibitemOpen
  \bibfield  {author} {\bibinfo {author} {\bibfnamefont {L.}~\bibnamefont {\ifmmode~\check{S}\else \v{S}\fi{}mejkal}}, \bibinfo {author} {\bibfnamefont {J.}~\bibnamefont {Sinova}}, \ and\ \bibinfo {author} {\bibfnamefont {T.}~\bibnamefont {Jungwirth}},\ }\href {\doibase 10.1103/PhysRevX.12.040501} {\bibfield  {journal} {\bibinfo  {journal} {Phys. Rev. X}\ }\textbf {\bibinfo {volume} {12}},\ \bibinfo {pages} {040501} (\bibinfo {year} {2022}{\natexlab{b}})}\BibitemShut {NoStop}%
\bibitem [{\citenamefont {Gomonay}\ \emph {et~al.}(2024)\citenamefont {Gomonay}, \citenamefont {Kravchuk}, \citenamefont {Jaeschke-Ubiergo}, \citenamefont {Yershov}, \citenamefont {Jungwirth}, \citenamefont {Šmejkal}, \citenamefont {Brink},\ and\ \citenamefont {Sinova}}]{Alter3}%
  \BibitemOpen
  \bibfield  {author} {\bibinfo {author} {\bibfnamefont {O.}~\bibnamefont {Gomonay}}, \bibinfo {author} {\bibfnamefont {V.~P.}\ \bibnamefont {Kravchuk}}, \bibinfo {author} {\bibfnamefont {R.}~\bibnamefont {Jaeschke-Ubiergo}}, \bibinfo {author} {\bibfnamefont {K.~V.}\ \bibnamefont {Yershov}}, \bibinfo {author} {\bibfnamefont {T.}~\bibnamefont {Jungwirth}}, \bibinfo {author} {\bibfnamefont {L.}~\bibnamefont {Šmejkal}}, \bibinfo {author} {\bibfnamefont {J.~v.~d.}\ \bibnamefont {Brink}}, \ and\ \bibinfo {author} {\bibfnamefont {J.}~\bibnamefont {Sinova}},\ }\href {\doibase 10.1038/s44306-024-00042-3} {\bibfield  {journal} {\bibinfo  {journal} {npj Spintronics}\ }\textbf {\bibinfo {volume} {2}},\ \bibinfo {pages} {35} (\bibinfo {year} {2024})}\BibitemShut {NoStop}%
\bibitem [{\citenamefont {Mazin}(2022)}]{Alter4}%
  \BibitemOpen
  \bibfield  {author} {\bibinfo {author} {\bibfnamefont {I.}~\bibnamefont {Mazin}} (\bibinfo {collaboration} {The PRX Editors}),\ }\href {\doibase 10.1103/PhysRevX.12.040002} {\bibfield  {journal} {\bibinfo  {journal} {Phys. Rev. X}\ }\textbf {\bibinfo {volume} {12}},\ \bibinfo {pages} {040002} (\bibinfo {year} {2022})}\BibitemShut {NoStop}%
\bibitem [{\citenamefont {Zhu}\ \emph {et~al.}(2023)\citenamefont {Zhu}, \citenamefont {Zhuang}, \citenamefont {Wu},\ and\ \citenamefont {Yan}}]{paritymixed}%
  \BibitemOpen
  \bibfield  {author} {\bibinfo {author} {\bibfnamefont {D.}~\bibnamefont {Zhu}}, \bibinfo {author} {\bibfnamefont {Z.-Y.}\ \bibnamefont {Zhuang}}, \bibinfo {author} {\bibfnamefont {Z.}~\bibnamefont {Wu}}, \ and\ \bibinfo {author} {\bibfnamefont {Z.}~\bibnamefont {Yan}},\ }\href {\doibase 10.1103/PhysRevB.108.184505} {\bibfield  {journal} {\bibinfo  {journal} {Phys. Rev. B}\ }\textbf {\bibinfo {volume} {108}},\ \bibinfo {pages} {184505} (\bibinfo {year} {2023})}\BibitemShut {NoStop}%
\bibitem [{\citenamefont {de~Carvalho}\ and\ \citenamefont {Freire}(2024)}]{AlterSC1}%
  \BibitemOpen
  \bibfield  {author} {\bibinfo {author} {\bibfnamefont {V.~S.}\ \bibnamefont {de~Carvalho}}\ and\ \bibinfo {author} {\bibfnamefont {H.}~\bibnamefont {Freire}},\ }\href {\doibase 10.1103/PhysRevB.110.L220503} {\bibfield  {journal} {\bibinfo  {journal} {Phys. Rev. B}\ }\textbf {\bibinfo {volume} {110}},\ \bibinfo {pages} {L220503} (\bibinfo {year} {2024})}\BibitemShut {NoStop}%
\bibitem [{\citenamefont {Hu}\ \emph {et~al.}(2026{\natexlab{a}})\citenamefont {Hu}, \citenamefont {Liu}, \citenamefont {Wang}, \citenamefont {Liu},\ and\ \citenamefont {Ohashi}}]{paritymixed2}%
  \BibitemOpen
  \bibfield  {author} {\bibinfo {author} {\bibfnamefont {H.}~\bibnamefont {Hu}}, \bibinfo {author} {\bibfnamefont {Z.}~\bibnamefont {Liu}}, \bibinfo {author} {\bibfnamefont {J.}~\bibnamefont {Wang}}, \bibinfo {author} {\bibfnamefont {X.-J.}\ \bibnamefont {Liu}}, \ and\ \bibinfo {author} {\bibfnamefont {Y.}~\bibnamefont {Ohashi}},\ }\href {\doibase 10.1103/f3fm-bgzz} {\bibfield  {journal} {\bibinfo  {journal} {Phys. Rev. B}\ }\textbf {\bibinfo {volume} {114}},\ \bibinfo {pages} {214509} (\bibinfo {year} {2026}{\natexlab{a}})}\BibitemShut {NoStop}%
\bibitem [{\citenamefont {Yuan}\ \emph {et~al.}(2026)\citenamefont {Yuan}, \citenamefont {Huang}, \citenamefont {Li},\ and\ \citenamefont {Zhou}}]{paritymixed3}%
  \BibitemOpen
  \bibfield  {author} {\bibinfo {author} {\bibfnamefont {L.}~\bibnamefont {Yuan}}, \bibinfo {author} {\bibfnamefont {J.}~\bibnamefont {Huang}}, \bibinfo {author} {\bibfnamefont {Y.-X.}\ \bibnamefont {Li}}, \ and\ \bibinfo {author} {\bibfnamefont {T.}~\bibnamefont {Zhou}},\ }\href {\doibase 10.1103/mymv-mgbh} {\bibfield  {journal} {\bibinfo  {journal} {Phys. Rev. B}\ }\textbf {\bibinfo {volume} {114}},\ \bibinfo {pages} {204502} (\bibinfo {year} {2026})}\BibitemShut {NoStop}%
\bibitem [{\citenamefont {Monkman}\ \emph {et~al.}(2026)\citenamefont {Monkman}, \citenamefont {Weng}, \citenamefont {Heinsdorf}, \citenamefont {Nocera}, \citenamefont {Barlas},\ and\ \citenamefont {Franz}}]{pwave}%
  \BibitemOpen
  \bibfield  {author} {\bibinfo {author} {\bibfnamefont {K.}~\bibnamefont {Monkman}}, \bibinfo {author} {\bibfnamefont {J.}~\bibnamefont {Weng}}, \bibinfo {author} {\bibfnamefont {N.}~\bibnamefont {Heinsdorf}}, \bibinfo {author} {\bibfnamefont {A.}~\bibnamefont {Nocera}}, \bibinfo {author} {\bibfnamefont {Y.}~\bibnamefont {Barlas}}, \ and\ \bibinfo {author} {\bibfnamefont {M.}~\bibnamefont {Franz}},\ }\href {\doibase 10.1103/52wh-1z5y} {\bibfield  {journal} {\bibinfo  {journal} {Phys. Rev. X}\ }\textbf {\bibinfo {volume} {16}},\ \bibinfo {pages} {011057} (\bibinfo {year} {2026})}\BibitemShut {NoStop}%
\bibitem [{\citenamefont {Rasmussen}\ \emph {et~al.}(2026)\citenamefont {Rasmussen}, \citenamefont {Gondolf}, \citenamefont {Barkman}, \citenamefont {Roig}, \citenamefont {Agterberg}, \citenamefont {Kreisel},\ and\ \citenamefont {Andersen}}]{pwave1}%
  \BibitemOpen
  \bibfield  {author} {\bibinfo {author} {\bibfnamefont {C.~L.~H.}\ \bibnamefont {Rasmussen}}, \bibinfo {author} {\bibfnamefont {J.}~\bibnamefont {Gondolf}}, \bibinfo {author} {\bibfnamefont {M.}~\bibnamefont {Barkman}}, \bibinfo {author} {\bibfnamefont {M.}~\bibnamefont {Roig}}, \bibinfo {author} {\bibfnamefont {D.~F.}\ \bibnamefont {Agterberg}}, \bibinfo {author} {\bibfnamefont {A.}~\bibnamefont {Kreisel}}, \ and\ \bibinfo {author} {\bibfnamefont {B.~M.}\ \bibnamefont {Andersen}},\ }\href {\doibase 10.1103/wzch-zzwg} {\bibfield  {journal} {\bibinfo  {journal} {Phys. Rev. B}\ }\textbf {\bibinfo {volume} {113}},\ \bibinfo {pages} {174513} (\bibinfo {year} {2026})}\BibitemShut {NoStop}%
\bibitem [{\citenamefont {Heung}\ and\ \citenamefont {Franz}(2025)}]{pwave2}%
  \BibitemOpen
  \bibfield  {author} {\bibinfo {author} {\bibfnamefont {T.~F.}\ \bibnamefont {Heung}}\ and\ \bibinfo {author} {\bibfnamefont {M.}~\bibnamefont {Franz}},\ }\href {\doibase 10.1103/PhysRevB.111.205145} {\bibfield  {journal} {\bibinfo  {journal} {Phys. Rev. B}\ }\textbf {\bibinfo {volume} {111}},\ \bibinfo {pages} {205145} (\bibinfo {year} {2025})}\BibitemShut {NoStop}%
\bibitem [{\citenamefont {Leraand}\ \emph {et~al.}(2025)\citenamefont {Leraand}, \citenamefont {M\ae{}land},\ and\ \citenamefont {Sudb\o{}}}]{pwave3}%
  \BibitemOpen
  \bibfield  {author} {\bibinfo {author} {\bibfnamefont {K.}~\bibnamefont {Leraand}}, \bibinfo {author} {\bibfnamefont {K.}~\bibnamefont {M\ae{}land}}, \ and\ \bibinfo {author} {\bibfnamefont {A.}~\bibnamefont {Sudb\o{}}},\ }\href {\doibase 10.1103/g4dl-1ff2} {\bibfield  {journal} {\bibinfo  {journal} {Phys. Rev. B}\ }\textbf {\bibinfo {volume} {112}},\ \bibinfo {pages} {104510} (\bibinfo {year} {2025})}\BibitemShut {NoStop}%
\bibitem [{\citenamefont {Hong}\ \emph {et~al.}(2025)\citenamefont {Hong}, \citenamefont {Park},\ and\ \citenamefont {Kim}}]{pwave4}%
  \BibitemOpen
  \bibfield  {author} {\bibinfo {author} {\bibfnamefont {S.}~\bibnamefont {Hong}}, \bibinfo {author} {\bibfnamefont {M.~J.}\ \bibnamefont {Park}}, \ and\ \bibinfo {author} {\bibfnamefont {K.-M.}\ \bibnamefont {Kim}},\ }\href {\doibase 10.1103/PhysRevB.111.054501} {\bibfield  {journal} {\bibinfo  {journal} {Phys. Rev. B}\ }\textbf {\bibinfo {volume} {111}},\ \bibinfo {pages} {054501} (\bibinfo {year} {2025})}\BibitemShut {NoStop}%
\bibitem [{\citenamefont {Liu}\ \emph {et~al.}(2026)\citenamefont {Liu}, \citenamefont {Hu},\ and\ \citenamefont {Liu}}]{AMandSC1}%
  \BibitemOpen
  \bibfield  {author} {\bibinfo {author} {\bibfnamefont {Z.}~\bibnamefont {Liu}}, \bibinfo {author} {\bibfnamefont {H.}~\bibnamefont {Hu}}, \ and\ \bibinfo {author} {\bibfnamefont {X.-J.}\ \bibnamefont {Liu}},\ }\href {\doibase 10.1088/1361-6633/ae9e46} {\bibfield  {journal} {\bibinfo  {journal} {Rep. Prog. Phys.}\ }\textbf {\bibinfo {volume} {89}},\ \bibinfo {pages} {094501} (\bibinfo {year} {2026})}\BibitemShut {NoStop}%
\bibitem [{\citenamefont {Jasiewicz}\ \emph {et~al.}(2026)\citenamefont {Jasiewicz}, \citenamefont {W\'ojcik}, \citenamefont {Nowak},\ and\ \citenamefont {Zegrodnik}}]{AMandSC2}%
  \BibitemOpen
  \bibfield  {author} {\bibinfo {author} {\bibfnamefont {K.}~\bibnamefont {Jasiewicz}}, \bibinfo {author} {\bibfnamefont {P.}~\bibnamefont {W\'ojcik}}, \bibinfo {author} {\bibfnamefont {M.~P.}\ \bibnamefont {Nowak}}, \ and\ \bibinfo {author} {\bibfnamefont {M.}~\bibnamefont {Zegrodnik}},\ }\href {\doibase 10.1038/s41535-026-00898-0} {\bibfield  {journal} {\bibinfo  {journal} {npj Quantum Mater.}\ }\textbf {\bibinfo {volume} {11}},\ \bibinfo {pages} {51} (\bibinfo {year} {2026})}\BibitemShut {NoStop}%
\bibitem [{\citenamefont {Lu}\ \emph {et~al.}(2025)\citenamefont {Lu}, \citenamefont {Li}, \citenamefont {Cao}, \citenamefont {Yuan}, \citenamefont {Zhang},\ and\ \citenamefont {Hu}}]{AMandSC3}%
  \BibitemOpen
  \bibfield  {author} {\bibinfo {author} {\bibfnamefont {C.}~\bibnamefont {Lu}}, \bibinfo {author} {\bibfnamefont {C.}~\bibnamefont {Li}}, \bibinfo {author} {\bibfnamefont {C.}~\bibnamefont {Cao}}, \bibinfo {author} {\bibfnamefont {H.}~\bibnamefont {Yuan}}, \bibinfo {author} {\bibfnamefont {F.-C.}\ \bibnamefont {Zhang}}, \ and\ \bibinfo {author} {\bibfnamefont {L.-H.}\ \bibnamefont {Hu}},\ }\href {https://arxiv.org/abs/2510.19083} {} (\bibinfo {year} {2025}),\ \Eprint {http://arxiv.org/abs/2510.19083} {arXiv:2510.19083} \BibitemShut {NoStop}%
\bibitem [{\citenamefont {Fu}\ \emph {et~al.}(2026)\citenamefont {Fu}, \citenamefont {Li},\ and\ \citenamefont {Trauzettel}}]{AMandSC4}%
  \BibitemOpen
  \bibfield  {author} {\bibinfo {author} {\bibfnamefont {B.}~\bibnamefont {Fu}}, \bibinfo {author} {\bibfnamefont {C.-A.}\ \bibnamefont {Li}}, \ and\ \bibinfo {author} {\bibfnamefont {B.}~\bibnamefont {Trauzettel}},\ }\href {\doibase 10.1103/hz7z-m9tn} {\bibfield  {journal} {\bibinfo  {journal} {Phys. Rev. Lett.}\ }\textbf {\bibinfo {volume} {137}},\ \bibinfo {pages} {096604} (\bibinfo {year} {2026})}\BibitemShut {NoStop}%
\bibitem [{\citenamefont {Ezawa}(2026)}]{AMandSC5}%
  \BibitemOpen
  \bibfield  {author} {\bibinfo {author} {\bibfnamefont {M.}~\bibnamefont {Ezawa}},\ }\href {https://arxiv.org/abs/2609.16084} {} (\bibinfo {year} {2026}),\ \Eprint {http://arxiv.org/abs/2609.16084} {arXiv:2609.16084} \BibitemShut {NoStop}%
\bibitem [{\citenamefont {Mukasa}\ and\ \citenamefont {Masaki}(2025)}]{AMandSC6}%
  \BibitemOpen
  \bibfield  {author} {\bibinfo {author} {\bibfnamefont {K.}~\bibnamefont {Mukasa}}\ and\ \bibinfo {author} {\bibfnamefont {Y.}~\bibnamefont {Masaki}},\ }\href {http://dx.doi.org/10.7566/JPSJ.94.064705} {\bibfield  {journal} {\bibinfo  {journal} {J. Phys. Soc. Jpn.}\ }\textbf {\bibinfo {volume} {94}},\ \bibinfo {pages} {064705} (\bibinfo {year} {2025})}\BibitemShut {NoStop}%
\bibitem [{\citenamefont {Li}(2024)}]{AMandSC7}%
  \BibitemOpen
  \bibfield  {author} {\bibinfo {author} {\bibfnamefont {Y.-X.}\ \bibnamefont {Li}},\ }\href {\doibase 10.1103/PhysRevB.109.224502} {\bibfield  {journal} {\bibinfo  {journal} {Phys. Rev. B}\ }\textbf {\bibinfo {volume} {109}},\ \bibinfo {pages} {224502} (\bibinfo {year} {2024})}\BibitemShut {NoStop}%
\bibitem [{\citenamefont {Franz}(2026)}]{AMandSC8}%
  \BibitemOpen
  \bibfield  {author} {\bibinfo {author} {\bibfnamefont {M.}~\bibnamefont {Franz}},\ }\href {https://arxiv.org/abs/2606.30766} {} (\bibinfo {year} {2026}),\ \Eprint {http://arxiv.org/abs/2606.30766} {arXiv:2606.30766} \BibitemShut {NoStop}%
\bibitem [{\citenamefont {Ramires}(2026)}]{AMandSC9}%
  \BibitemOpen
  \bibfield  {author} {\bibinfo {author} {\bibfnamefont {A.}~\bibnamefont {Ramires}},\ }\href {\doibase 10.1103/jr65-4273} {\bibfield  {journal} {\bibinfo  {journal} {Phys. Rev. Res.}\ }\textbf {\bibinfo {volume} {8}},\ \bibinfo {pages} {L012025} (\bibinfo {year} {2026})}\BibitemShut {NoStop}%
\bibitem [{\citenamefont {Sun}\ \emph {et~al.}(2025)\citenamefont {Sun}, \citenamefont {Liu}, \citenamefont {Zhang},\ and\ \citenamefont {Qiao}}]{AMandSC10}%
  \BibitemOpen
  \bibfield  {author} {\bibinfo {author} {\bibfnamefont {H.-Y.}\ \bibnamefont {Sun}}, \bibinfo {author} {\bibfnamefont {L.}~\bibnamefont {Liu}}, \bibinfo {author} {\bibfnamefont {Y.-T.}\ \bibnamefont {Zhang}}, \ and\ \bibinfo {author} {\bibfnamefont {Z.}~\bibnamefont {Qiao}},\ }\href {\doibase 10.1103/g17w-xs73} {\bibfield  {journal} {\bibinfo  {journal} {Phys. Rev. B}\ }\textbf {\bibinfo {volume} {112}},\ \bibinfo {pages} {195402} (\bibinfo {year} {2025})}\BibitemShut {NoStop}%
\bibitem [{\citenamefont {Tan}\ \emph {et~al.}(2026)\citenamefont {Tan}, \citenamefont {Liu}, \citenamefont {Zeng}, \citenamefont {Ying}, \citenamefont {Cao},\ and\ \citenamefont {Tang}}]{pwave10}%
  \BibitemOpen
  \bibfield  {author} {\bibinfo {author} {\bibfnamefont {S.}~\bibnamefont {Tan}}, \bibinfo {author} {\bibfnamefont {J.}~\bibnamefont {Liu}}, \bibinfo {author} {\bibfnamefont {M.}~\bibnamefont {Zeng}}, \bibinfo {author} {\bibfnamefont {T.}~\bibnamefont {Ying}}, \bibinfo {author} {\bibfnamefont {Z.}~\bibnamefont {Cao}}, \ and\ \bibinfo {author} {\bibfnamefont {H.-K.}\ \bibnamefont {Tang}},\ }\href {https://arxiv.org/abs/2601.11267} {} (\bibinfo {year} {2026}),\ \Eprint {http://arxiv.org/abs/2601.11267} {arXiv:2601.11267} \BibitemShut {NoStop}%
\bibitem [{\citenamefont {Zou}\ \emph {et~al.}(2026)\citenamefont {Zou}, \citenamefont {Fernandes},\ and\ \citenamefont {Fradkin}}]{fluctuations1}%
  \BibitemOpen
  \bibfield  {author} {\bibinfo {author} {\bibfnamefont {X.}~\bibnamefont {Zou}}, \bibinfo {author} {\bibfnamefont {R.~M.}\ \bibnamefont {Fernandes}}, \ and\ \bibinfo {author} {\bibfnamefont {E.}~\bibnamefont {Fradkin}},\ }\href {\doibase 10.1103/v8yz-2vp5} {\bibfield  {journal} {\bibinfo  {journal} {Phys. Rev. B}\ }\textbf {\bibinfo {volume} {114}},\ \bibinfo {pages} {014504} (\bibinfo {year} {2026})}\BibitemShut {NoStop}%
\bibitem [{\citenamefont {Parshukov}\ and\ \citenamefont {Schnyder}(2026)}]{exotic}%
  \BibitemOpen
  \bibfield  {author} {\bibinfo {author} {\bibfnamefont {K.}~\bibnamefont {Parshukov}}\ and\ \bibinfo {author} {\bibfnamefont {A.~P.}\ \bibnamefont {Schnyder}},\ }\href {\doibase 10.1103/7zl4-35wd} {\bibfield  {journal} {\bibinfo  {journal} {Phys. Rev. B}\ }\textbf {\bibinfo {volume} {114}},\ \bibinfo {pages} {254409} (\bibinfo {year} {2026})}\BibitemShut {NoStop}%
\bibitem [{\citenamefont {Chakraborty}\ and\ \citenamefont {Black-Schaffer}(2024)}]{FFLO1}%
  \BibitemOpen
  \bibfield  {author} {\bibinfo {author} {\bibfnamefont {D.}~\bibnamefont {Chakraborty}}\ and\ \bibinfo {author} {\bibfnamefont {A.~M.}\ \bibnamefont {Black-Schaffer}},\ }\href {\doibase 10.1103/PhysRevB.110.L060508} {\bibfield  {journal} {\bibinfo  {journal} {Phys. Rev. B}\ }\textbf {\bibinfo {volume} {110}},\ \bibinfo {pages} {L060508} (\bibinfo {year} {2024})}\BibitemShut {NoStop}%
\bibitem [{\citenamefont {Liu}\ and\ \citenamefont {Hu}(2026)}]{FFLO2}%
  \BibitemOpen
  \bibfield  {author} {\bibinfo {author} {\bibfnamefont {X.-J.}\ \bibnamefont {Liu}}\ and\ \bibinfo {author} {\bibfnamefont {H.}~\bibnamefont {Hu}},\ }\href {\doibase 10.1007/s43673-026-00187-9} {\bibfield  {journal} {\bibinfo  {journal} {AAPPS Bull}\ }\textbf {\bibinfo {volume} {36}},\ \bibinfo {pages} {6} (\bibinfo {year} {2026})}\BibitemShut {NoStop}%
\bibitem [{\citenamefont {Sumita}\ \emph {et~al.}(2025)\citenamefont {Sumita}, \citenamefont {Naka},\ and\ \citenamefont {Seo}}]{FFLO3}%
  \BibitemOpen
  \bibfield  {author} {\bibinfo {author} {\bibfnamefont {S.}~\bibnamefont {Sumita}}, \bibinfo {author} {\bibfnamefont {M.}~\bibnamefont {Naka}}, \ and\ \bibinfo {author} {\bibfnamefont {H.}~\bibnamefont {Seo}},\ }\href {\doibase 10.1103/3k12-2467} {\bibfield  {journal} {\bibinfo  {journal} {Phys. Rev. B}\ }\textbf {\bibinfo {volume} {112}},\ \bibinfo {pages} {144510} (\bibinfo {year} {2025})}\BibitemShut {NoStop}%
\bibitem [{\citenamefont {Hu}\ \emph {et~al.}(2026{\natexlab{b}})\citenamefont {Hu}, \citenamefont {Liu}, \citenamefont {Wang},\ and\ \citenamefont {Liu}}]{FFLO4}%
  \BibitemOpen
  \bibfield  {author} {\bibinfo {author} {\bibfnamefont {H.}~\bibnamefont {Hu}}, \bibinfo {author} {\bibfnamefont {Z.}~\bibnamefont {Liu}}, \bibinfo {author} {\bibfnamefont {J.}~\bibnamefont {Wang}}, \ and\ \bibinfo {author} {\bibfnamefont {X.-J.}\ \bibnamefont {Liu}},\ }\href {\doibase 10.1103/whw7-hdtg} {\bibfield  {journal} {\bibinfo  {journal} {Phys. Rev. B}\ }\textbf {\bibinfo {volume} {114}},\ \bibinfo {pages} {165124} (\bibinfo {year} {2026}{\natexlab{b}})}\BibitemShut {NoStop}%
\bibitem [{\citenamefont {Sim}\ and\ \citenamefont {Knolle}(2025)}]{PDW1}%
  \BibitemOpen
  \bibfield  {author} {\bibinfo {author} {\bibfnamefont {G.}~\bibnamefont {Sim}}\ and\ \bibinfo {author} {\bibfnamefont {J.}~\bibnamefont {Knolle}},\ }\href {\doibase 10.1103/b7rh-v7nq} {\bibfield  {journal} {\bibinfo  {journal} {Phys. Rev. B}\ }\textbf {\bibinfo {volume} {112}},\ \bibinfo {pages} {L020502} (\bibinfo {year} {2025})}\BibitemShut {NoStop}%
\bibitem [{\citenamefont {Brekke}\ \emph {et~al.}(2023)\citenamefont {Brekke}, \citenamefont {Brataas},\ and\ \citenamefont {Sudb\o{}}}]{AlterSC2}%
  \BibitemOpen
  \bibfield  {author} {\bibinfo {author} {\bibfnamefont {B.}~\bibnamefont {Brekke}}, \bibinfo {author} {\bibfnamefont {A.}~\bibnamefont {Brataas}}, \ and\ \bibinfo {author} {\bibfnamefont {A.}~\bibnamefont {Sudb\o{}}},\ }\href {\doibase 10.1103/PhysRevB.108.224421} {\bibfield  {journal} {\bibinfo  {journal} {Phys. Rev. B}\ }\textbf {\bibinfo {volume} {108}},\ \bibinfo {pages} {224421} (\bibinfo {year} {2023})}\BibitemShut {NoStop}%
\bibitem [{\citenamefont {Barkman}\ \emph {et~al.}(2026)\citenamefont {Barkman}, \citenamefont {Kreisel},\ and\ \citenamefont {Andersen}}]{SLP}%
  \BibitemOpen
  \bibfield  {author} {\bibinfo {author} {\bibfnamefont {M.}~\bibnamefont {Barkman}}, \bibinfo {author} {\bibfnamefont {A.}~\bibnamefont {Kreisel}}, \ and\ \bibinfo {author} {\bibfnamefont {B.~M.}\ \bibnamefont {Andersen}},\ }\href {https://arxiv.org/abs/2610.16507} {} (\bibinfo {year} {2026}),\ \Eprint {http://arxiv.org/abs/2610.16507} {arXiv:2610.16507} \BibitemShut {NoStop}%
\bibitem [{\citenamefont {Ma}\ \emph {et~al.}(2026)\citenamefont {Ma}, \citenamefont {Wu}, \citenamefont {Li}, \citenamefont {Hu}, \citenamefont {Dai},\ and\ \citenamefont {Cao}}]{AMandSC11}%
  \BibitemOpen
  \bibfield  {author} {\bibinfo {author} {\bibfnamefont {X.}~\bibnamefont {Ma}}, \bibinfo {author} {\bibfnamefont {S.}~\bibnamefont {Wu}}, \bibinfo {author} {\bibfnamefont {Z.}~\bibnamefont {Li}}, \bibinfo {author} {\bibfnamefont {L.}~\bibnamefont {Hu}}, \bibinfo {author} {\bibfnamefont {J.}~\bibnamefont {Dai}}, \ and\ \bibinfo {author} {\bibfnamefont {C.}~\bibnamefont {Cao}},\ }\href {\doibase 10.1103/gkrn-pbjb} {\bibfield  {journal} {\bibinfo  {journal} {Phys. Rev. B}\ }\textbf {\bibinfo {volume} {114}},\ \bibinfo {pages} {L080509} (\bibinfo {year} {2026})}\BibitemShut {NoStop}%
\bibitem [{\citenamefont {Wu}\ \emph {et~al.}(2025)\citenamefont {Wu}, \citenamefont {Wang},\ and\ \citenamefont {Fernandes}}]{AMfluctuationPRL}%
  \BibitemOpen
  \bibfield  {author} {\bibinfo {author} {\bibfnamefont {Y.-M.}\ \bibnamefont {Wu}}, \bibinfo {author} {\bibfnamefont {Y.}~\bibnamefont {Wang}}, \ and\ \bibinfo {author} {\bibfnamefont {R.~M.}\ \bibnamefont {Fernandes}},\ }\href {\doibase 10.1103/dlpb-gfct} {\bibfield  {journal} {\bibinfo  {journal} {Phys. Rev. Lett.}\ }\textbf {\bibinfo {volume} {135}},\ \bibinfo {pages} {156001} (\bibinfo {year} {2025})}\BibitemShut {NoStop}%
\bibitem [{\citenamefont {Das}\ \emph {et~al.}(2024)\citenamefont {Das}, \citenamefont {Leeb}, \citenamefont {Knolle},\ and\ \citenamefont {Knap}}]{coldatom}%
  \BibitemOpen
  \bibfield  {author} {\bibinfo {author} {\bibfnamefont {P.}~\bibnamefont {Das}}, \bibinfo {author} {\bibfnamefont {V.}~\bibnamefont {Leeb}}, \bibinfo {author} {\bibfnamefont {J.}~\bibnamefont {Knolle}}, \ and\ \bibinfo {author} {\bibfnamefont {M.}~\bibnamefont {Knap}},\ }\href {\doibase 10.1103/PhysRevLett.132.263402} {\bibfield  {journal} {\bibinfo  {journal} {Phys. Rev. Lett.}\ }\textbf {\bibinfo {volume} {132}},\ \bibinfo {pages} {263402} (\bibinfo {year} {2024})}\BibitemShut {NoStop}%
\bibitem [{SM()}]{SM}%
  \BibitemOpen
  \href@noop {} {}\bibinfo {note} {See Supplemental Material at [URL will be inserted by publisher] for details of the symmetry analysis, the two-sublattice RPA formalism, pairing vertices and gap equations, additional RPA results, the self-consistent calculation of the nonlinear gap equation, and Chern-number calculations.}\BibitemShut {Stop}%
\bibitem [{\citenamefont {He}\ \emph {et~al.}(2025)\citenamefont {He}, \citenamefont {Zhao}, \citenamefont {Luo},\ and\ \citenamefont {Hu}}]{ttd}%
  \BibitemOpen
  \bibfield  {author} {\bibinfo {author} {\bibfnamefont {S.}~\bibnamefont {He}}, \bibinfo {author} {\bibfnamefont {J.}~\bibnamefont {Zhao}}, \bibinfo {author} {\bibfnamefont {H.-G.}\ \bibnamefont {Luo}}, \ and\ \bibinfo {author} {\bibfnamefont {S.}~\bibnamefont {Hu}},\ }\href {\doibase 10.1103/4mv8-tb66} {\bibfield  {journal} {\bibinfo  {journal} {Phys. Rev. B}\ }\textbf {\bibinfo {volume} {112}},\ \bibinfo {pages} {035108} (\bibinfo {year} {2025})}\BibitemShut {NoStop}%
\bibitem [{\citenamefont {Zhang}\ \emph {et~al.}(2024)\citenamefont {Zhang}, \citenamefont {Sun}, \citenamefont {Liu}, \citenamefont {Liu}, \citenamefont {Chen},\ and\ \citenamefont {Yang}}]{RPA1}%
  \BibitemOpen
  \bibfield  {author} {\bibinfo {author} {\bibfnamefont {M.}~\bibnamefont {Zhang}}, \bibinfo {author} {\bibfnamefont {H.}~\bibnamefont {Sun}}, \bibinfo {author} {\bibfnamefont {Y.-B.}\ \bibnamefont {Liu}}, \bibinfo {author} {\bibfnamefont {Q.}~\bibnamefont {Liu}}, \bibinfo {author} {\bibfnamefont {W.-Q.}\ \bibnamefont {Chen}}, \ and\ \bibinfo {author} {\bibfnamefont {F.}~\bibnamefont {Yang}},\ }\href {\doibase 10.1103/PhysRevB.110.L180501} {\bibfield  {journal} {\bibinfo  {journal} {Phys. Rev. B}\ }\textbf {\bibinfo {volume} {110}},\ \bibinfo {pages} {L180501} (\bibinfo {year} {2024})}\BibitemShut {NoStop}%
\bibitem [{\citenamefont {Liu}\ \emph {et~al.}(2018)\citenamefont {Liu}, \citenamefont {Zhang}, \citenamefont {Chen},\ and\ \citenamefont {Yang}}]{RPA2}%
  \BibitemOpen
  \bibfield  {author} {\bibinfo {author} {\bibfnamefont {C.-C.}\ \bibnamefont {Liu}}, \bibinfo {author} {\bibfnamefont {L.-D.}\ \bibnamefont {Zhang}}, \bibinfo {author} {\bibfnamefont {W.-Q.}\ \bibnamefont {Chen}}, \ and\ \bibinfo {author} {\bibfnamefont {F.}~\bibnamefont {Yang}},\ }\href {\doibase 10.1103/PhysRevLett.121.217001} {\bibfield  {journal} {\bibinfo  {journal} {Phys. Rev. Lett.}\ }\textbf {\bibinfo {volume} {121}},\ \bibinfo {pages} {217001} (\bibinfo {year} {2018})}\BibitemShut {NoStop}%
\bibitem [{\citenamefont {Graser}\ \emph {et~al.}(2009)\citenamefont {Graser}, \citenamefont {Maier}, \citenamefont {Hirschfeld},\ and\ \citenamefont {Scalapino}}]{RPA3}%
  \BibitemOpen
  \bibfield  {author} {\bibinfo {author} {\bibfnamefont {S.}~\bibnamefont {Graser}}, \bibinfo {author} {\bibfnamefont {T.~A.}\ \bibnamefont {Maier}}, \bibinfo {author} {\bibfnamefont {P.~J.}\ \bibnamefont {Hirschfeld}}, \ and\ \bibinfo {author} {\bibfnamefont {D.~J.}\ \bibnamefont {Scalapino}},\ }\href {\doibase 10.1088/1367-2630/11/2/025016} {\bibfield  {journal} {\bibinfo  {journal} {New Journal of Physics}\ }\textbf {\bibinfo {volume} {11}},\ \bibinfo {pages} {025016} (\bibinfo {year} {2009})}\BibitemShut {NoStop}%
\bibitem [{\citenamefont {R\o{}mer}\ \emph {et~al.}(2015)\citenamefont {R\o{}mer}, \citenamefont {Kreisel}, \citenamefont {Eremin}, \citenamefont {Malakhov}, \citenamefont {Maier}, \citenamefont {Hirschfeld},\ and\ \citenamefont {Andersen}}]{RPAsingleband}%
  \BibitemOpen
  \bibfield  {author} {\bibinfo {author} {\bibfnamefont {A.~T.}\ \bibnamefont {R\o{}mer}}, \bibinfo {author} {\bibfnamefont {A.}~\bibnamefont {Kreisel}}, \bibinfo {author} {\bibfnamefont {I.}~\bibnamefont {Eremin}}, \bibinfo {author} {\bibfnamefont {M.~A.}\ \bibnamefont {Malakhov}}, \bibinfo {author} {\bibfnamefont {T.~A.}\ \bibnamefont {Maier}}, \bibinfo {author} {\bibfnamefont {P.~J.}\ \bibnamefont {Hirschfeld}}, \ and\ \bibinfo {author} {\bibfnamefont {B.~M.}\ \bibnamefont {Andersen}},\ }\href {\doibase 10.1103/PhysRevB.92.104505} {\bibfield  {journal} {\bibinfo  {journal} {Phys. Rev. B}\ }\textbf {\bibinfo {volume} {92}},\ \bibinfo {pages} {104505} (\bibinfo {year} {2015})}\BibitemShut {NoStop}%
\bibitem [{\citenamefont {Sigrist}\ and\ \citenamefont {Ueda}(1991)}]{sym1}%
  \BibitemOpen
  \bibfield  {author} {\bibinfo {author} {\bibfnamefont {M.}~\bibnamefont {Sigrist}}\ and\ \bibinfo {author} {\bibfnamefont {K.}~\bibnamefont {Ueda}},\ }\href {\doibase 10.1103/RevModPhys.63.239} {\bibfield  {journal} {\bibinfo  {journal} {Rev. Mod. Phys.}\ }\textbf {\bibinfo {volume} {63}},\ \bibinfo {pages} {239} (\bibinfo {year} {1991})}\BibitemShut {NoStop}%
\bibitem [{\citenamefont {Sigrist}(2005)}]{sym2}%
  \BibitemOpen
  \bibfield  {author} {\bibinfo {author} {\bibfnamefont {M.}~\bibnamefont {Sigrist}},\ }\href {\doibase 10.1063/1.2080350} {\bibfield  {journal} {\bibinfo  {journal} {AIP Conference Proceedings}\ }\textbf {\bibinfo {volume} {789}},\ \bibinfo {pages} {165} (\bibinfo {year} {2005})}\BibitemShut {NoStop}%
\bibitem [{\citenamefont {Cheng}\ \emph {et~al.}(2010)\citenamefont {Cheng}, \citenamefont {Sun}, \citenamefont {Galitski},\ and\ \citenamefont {Das~Sarma}}]{MengCheng}%
  \BibitemOpen
  \bibfield  {author} {\bibinfo {author} {\bibfnamefont {M.}~\bibnamefont {Cheng}}, \bibinfo {author} {\bibfnamefont {K.}~\bibnamefont {Sun}}, \bibinfo {author} {\bibfnamefont {V.}~\bibnamefont {Galitski}}, \ and\ \bibinfo {author} {\bibfnamefont {S.}~\bibnamefont {Das~Sarma}},\ }\href {\doibase 10.1103/PhysRevB.81.024504} {\bibfield  {journal} {\bibinfo  {journal} {Phys. Rev. B}\ }\textbf {\bibinfo {volume} {81}},\ \bibinfo {pages} {024504} (\bibinfo {year} {2010})}\BibitemShut {NoStop}%
\bibitem [{\citenamefont {Sauls}\ \emph {et~al.}(2015)\citenamefont {Sauls}, \citenamefont {Wu},\ and\ \citenamefont {Chung}}]{chiralandhelicaldeg}%
  \BibitemOpen
  \bibfield  {author} {\bibinfo {author} {\bibfnamefont {J.~A.}\ \bibnamefont {Sauls}}, \bibinfo {author} {\bibfnamefont {H.}~\bibnamefont {Wu}}, \ and\ \bibinfo {author} {\bibfnamefont {S.~B.}\ \bibnamefont {Chung}},\ }\href {\doibase 10.3389/fphy.2015.00036} {\bibfield  {journal} {\bibinfo  {journal} {Frontiers in Physics}\ }\textbf {\bibinfo {volume} {Volume 3 - 2015}} (\bibinfo {year} {2015}),\ 10.3389/fphy.2015.00036}\BibitemShut {NoStop}%
\bibitem [{\citenamefont {Qi}\ and\ \citenamefont {Zhang}(2011)}]{chernnumber2}%
  \BibitemOpen
  \bibfield  {author} {\bibinfo {author} {\bibfnamefont {X.-L.}\ \bibnamefont {Qi}}\ and\ \bibinfo {author} {\bibfnamefont {S.-C.}\ \bibnamefont {Zhang}},\ }\href {\doibase 10.1103/RevModPhys.83.1057} {\bibfield  {journal} {\bibinfo  {journal} {Rev. Mod. Phys.}\ }\textbf {\bibinfo {volume} {83}},\ \bibinfo {pages} {1057} (\bibinfo {year} {2011})}\BibitemShut {NoStop}%
\end{thebibliography}%

\end{document}